\documentclass[reprint,amsmath,amssymb,aps,prx]{revtex4-2}%prl is other option

\usepackage{graphicx}
\usepackage{dcolumn}
\usepackage{bm}
\usepackage{upgreek}

\usepackage{booktabs} % for much better looking tables
\usepackage{array} % for better arrays (eg matrices) in maths
\usepackage{paralist} % very flexible & customisable lists (eg. enumerate/itemize, etc.)
\usepackage{verbatim} % adds environment for commenting out blocks of text & for better verbatim
\usepackage{color,soul} % adds hl

\usepackage{fancyhdr} % This should be set AFTER setting up the page geometry
\begin{document}

\title{Rapid Characterization of Junction Defect Density in Superconducting Qubits}
\author{Northrop Grumman Quantum Computing Team}
\affiliation{Northrop Grumman Corporation, Linthicum, Maryland 21090, USA}
\date{\today}

\begin{abstract}
We develop a method to characterize an ensemble of two-level systems (TLS) across a large frequency space by performing a fast frequency sweep in flux qubits. The measurement of the ensemble is dominated by strongly coupled TLS that are in or near the Josephson junction, which contains the large fields necessary for strong coupling to the TLS. We use this platform to assess 1496 flux qubits across 16 wafers to assess fabrication recipes. Fitting distributions of loss with a numerical simulation shows strong agreement with the data for TLS with dipole moments of 2.5~Debye and a TLS density of $\sigma=$~0.5~--~1~$\rm GHz^{-1}\upmu m^{-2}$, with the density depending on the fabrication recipe. Switching to an electron beam lithography process and cleaning the wafer with a buffered oxide etch process prior to junction deposition shows a reduction in $\sigma$.
\end{abstract}

\maketitle

\section{\label{sec:intro} Introduction}

Superconducting qubits are a promising technology for building a fault-tolerant quantum computer. Several groups have continued to improve single qubit coherence times, now exceeding 1~$\rm ms$ \cite{Gingras_2025, Bland_2025, Bal_2024}. The qubit performance improvements have been achieved through a combination of improved fabrication processes for the qubit capacitor metals and designing the capacitors to reduce the field strengths of the qubit mode. These changes target a reduced interaction with two-level system defects (TLS) \cite{Muller_2019} that constitute the lossy dielectric bath. These changes have enabled a demonstration of error correction below the surface code threshold \cite{Threshold_2024}.

As quantum computing systems continue to grow, rare interactions become a limitation. Of particular concern are interactions with TLS in or near the Josephson junctions that are strongly coupled to the qubit mode. The junctions occupy a small fraction of the total device area, such that most devices can statistically avoid interacting with these TLS. However, the short distance between the junction electrodes gives rise to high field strengths. The strength of these fields is such that TLS within a few hundred nanometers of the junction result in strong coupling \cite{Weeden_2025, Lisenfeld_2026a}.

The strong coupling causes a severe degradation of qubit performance, particularly for large-area-junction qubit approaches \cite{Colao_Zanuz_2025}, and can facilitate swapping between modes \cite{Lisenfeld_2026b}. Furthermore, strongly coupled defects provide a dominant loss mechanism for adiabatic gates and readout, e.g., the recently demonstrated 10~ns readout times using a flux-qubit-based readout, due to the large frequency space traversed \cite{readout_paper}. The wide-reaching impact of strongly coupled defects motivates fabrication improvements to the junction oxide and surrounding environment. The first step to improving fabrication is to develop a reliable and efficient way to measure TLS densities.

Previous studies used phase qubits to estimate the areal TLS density in $\rm Al/AlO_x/Al$ junctions at $\sigma=$~0.5~$\rm GHz^{-1}\upmu m^{-2}$ \cite{Martinis_2005, Sun_2012, Tan_2015}, suggesting that typical modern transmon designs would expect to observe a strongly coupled defect at a rate of one per 10~--~20 GHz. These measurements provide vital estimates of the TLS densities in the junction, but modern qubit designs use smaller area junctions, and consequently different processing, further necessitating a renewed assessment of the defect density.

To compare with the historic measurements, we use TLS spectroscopy~\cite{Barends_2013} on transmons to estimate the TLS density in the junctions, and show the estimated defect density is in line with reported values. However, the long characterization time of this approach makes it unfit as a target metric to benchmark fabrication changes. To address this issue, we develop an alternative method of characterizing strongly coupled TLS using flux qubits. We define a new metric based on the probability that the flux qubit excited state survives its rapid frequency sweep through a collection of TLS. Each flux qubit characterization samples more than 10 GHz of frequency space in the time it typically takes to perform a single $T_1$ measurement, which is typically only sensitive to TLS within a few MHz. We perform numerical simulations of TLS in and near the junction to validate our approach. We find this accurately reproduces the multiple orders of magnitude extent of the observed distributions. These results are in line with previous estimates of defect densities \cite{Martinis_2005,Weeden_2025} and our transmon measurements, suggesting that the model is capturing the underlying physics and improvements in our metric will correlate with a reduction of strongly coupled TLS.

We use this novel technique to identify the result of fabrication splits and determine wafer-to-wafer variations. We corroborate that thicker bottom electrodes, shown in Ref.~\cite{Wolff_2026}, result in an improvement. Furthermore, we show improvements from a buffered oxide etch (BOE) pre-clean and from using electron beam lithography (EBL) instead of deep UV lithography for the junction definition. Finally, junctions with one fifth of the area were measured to corroborate the scaling of performance with junction area.

\section{TLS Spectroscopy}

For an estimate of the junction TLS density using a traditional spectroscopic method, we collect TLS-qubit coupling strength statistics in tunable transmon devices with 0.5~$\rm \upmu m^2$ of total junction area. To detect the TLS, we perform a standard $T_1$ measurement as a function of qubit frequency. strongly coupled TLS have coupling strengths exceeding the coherence time of the qubit, such that vacuum Rabi oscillations are observed when the qubit is biased near the TLS. The frequencies of these oscillations are direct measurements of the TLS-qubit avoided crossing splitting size, $S$.

\begin{figure}[t]
\includegraphics[width=0.5\textwidth]{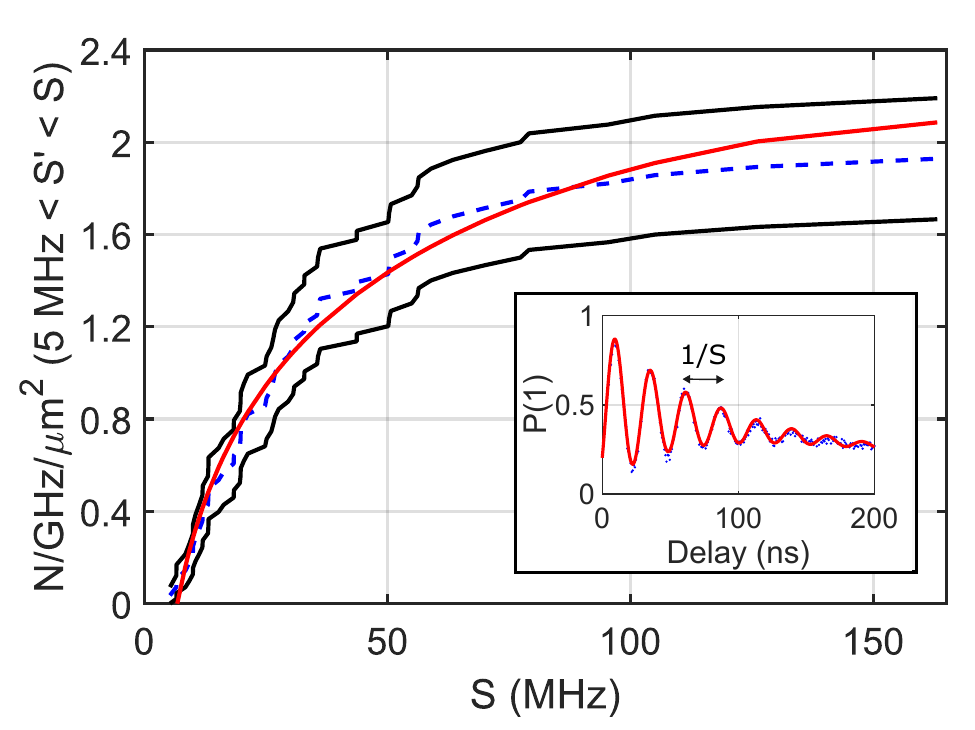}
\caption{\label{fig:static_characterization} Distribution of strongly coupled TLS (S$>$5 MHz) on a transmon. The cumulative distribution function of the splitting size, $S$, for the 54 identified strongly coupled TLS over 56 GHz of frequency space is shown in the dashed-blue line. The black solid lines are the 95\% confidence interval based on a Poisson point process. The solid red line is the fit to the data using Eq.~\ref{eq:smax_pdf}, where we find a defect density of $\sigma = 0.7 \pm 0.2~\rm GHz^{-1}\upmu m^{-2}$. To determine the splitting strength, we measured the vacuum Rabi oscillation frequency with the qubit on resonance with each detected TLS. An example curve is shown in the inset.}
\end{figure}

We performed this experiment across a cumulative 56~GHz of transmon frequency space on 54 qubits, and characterized 54 strongly coupled TLS in this fashion. The standard tunneling model (STM) of TLS predicts the distribution of $S$ in a region of uniform electric field, as in the Josephson junction tunneling barrier, as 
\begin{equation} \label{eq:smax_pdf}
\frac{d^2N}{dEdS} = \sigma A \frac{\sqrt{1-S^2/S_{max}^2}}{S}.
\end{equation}
Here, $\frac{d^2N}{dEdS}$ is the density of states per splitting size; the maximum splitting size, $S_{max}$, is set by the strength of the electric field and the TLS dipole moment; $\sigma$ is the material-dependent density of TLS per unit energy per unit area; and $A$ is the area of the interface \cite{Martinis_2005}. An empirical cumulative distribution function (CDF) of measured $S$ values normalized by the total swept transmon energy range can be fit by integrating Eq.~\ref{eq:smax_pdf} from $S_{min}$ to some splitting size $S'$, where $S_{min}$ is the minimum sensitivity of the splitting size measurement (see Fig.~\ref{fig:static_characterization}). We fit the CDF to extract $\rm \rho \equiv \sigma A= 0.35 \pm 0.07~GHz^{-1}$. Note that this definition of $\rho$ is independent of the measurement sensitivity ($S_{min}$), unlike the raw number of TLS per unit frequency.

While this analysis provides an estimate of the underlying defect density, the large sweep frequency required to find TLS, which are then individually characterized, leads to a low number of total defects characterized per device. The effective shot noise from the low total of characterized defects manifests as a large confidence interval in the extracted parameters, where we observe a 20\% standard error in the estimated defect density. The large uncertainty from the resource-intensive scan required to extract these parameters motivates an improved device design that can quickly characterize an ensemble of TLS, thereby mitigating the shot noise limitation.

\section{\label{sec:device}Flux Qubit Design}

\begin{figure}[tbp]
\includegraphics[width=0.5\textwidth]{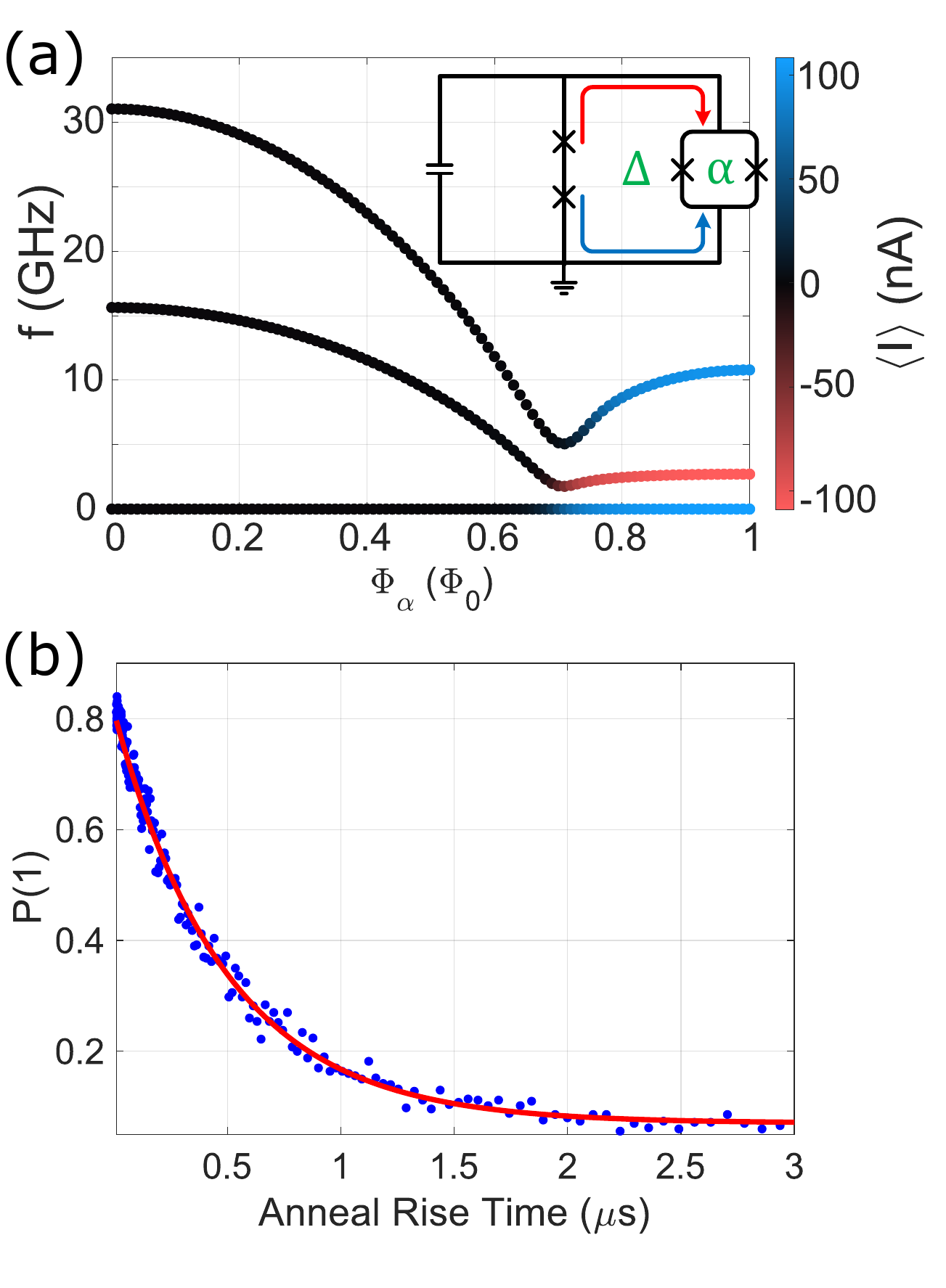}
\caption{\label{fig:fq_spec_and_taud} (a) Calculated flux qubit spectrum colored by persistent current. The lowest three energy levels are shown. For an appropriately tuned $\Phi_\Delta$, alternating circulating current states form, allowing for distinguishing the qubit state, as shown by the black changing to blue (red) for the qubit transitioning from $|0\rangle$ to $|R\rangle$ ($|1\rangle$ to $|L\rangle$). The inset shows the circuit diagram along with the bias loop and circulating current mode definitions. This example qubit spectrum has around 13 GHz of frequency space where the qubit is sensitive to TLS, losing the sensitivity after forming a persistent current. (b) A representative $\tau_D$ measurement. By varying the time to perform the flux qubit anneal, the Landau-Zener transition to the TLS changes, giving rise to a decaying exponential. The characteristic time from the decaying exponential fit is defined as $\tau_D$, which is 0.5 $\upmu$s for the data shown.}
\end{figure}

Our approach to efficiently measure the density of strongly coupled TLS leverages flux qubits with a large, tunable frequency spectrum. A circuit diagram and spectrum are shown in Fig.~\ref{fig:fq_spec_and_taud}a. To understand the device operation, it is useful to consider the potential landscape of the flux qubit. The potential is set by a junction ($L_J\approx 5$ nH) to ground (we use a compound junction to form the denoted $\alpha$ loop) and an inductor ($L\approx 10$ nH) to ground (we use two junctions in series to form the denoted $\Delta$ loop for a compact footprint and increased total junction area). The junction provides a sinusoidal potential that adds with the inductive quadratic potential, forming the combined potential of

\begin{equation} \label{eq:u}
U(\hat{\phi})=E_L \left(\hat{\phi}-\Phi_\Delta\right)^2 - E_J \cos{(\pi\Phi_\alpha)}\cos{(2\pi\hat{\phi})},
\end{equation}

\noindent where $E_L$ is the inductive energy, $E_J$ is the Josephson energy, $\Phi_{\alpha(\Delta)}$ is the flux in the $\alpha$($\Delta$) loop, and  $\hat{\phi}$ is the superconducting phase difference between the qubit island and ground.

$\Phi_\Delta$ adjusts the phase difference between the quadratic and sinusoidal potentials, effectively providing a tilt to the potential landscape. We keep this bias near zero, only applying a small tilt to break the degeneracy of the two lowest energy states. $\Phi_\alpha$ changes the amplitude of the sinusoidal term. At $\Phi_\alpha=0$, the two potential terms are both minimized at $\phi=0$, providing a strong harmonic-like mode leading to a high-frequency photonic state. While in a photonic state, the qubit will interact with TLS. 

At $\Phi_\alpha=\Phi_0$, the sinusoidal term is inverted, leading to a multi-well potential. The number of wells formed is set by $\beta_L=L/L_J \approx 2$, and these wells correspond to two different circulating current states. Once a circulating current state is formed, the interaction with TLS is suppressed. For our design, the transformation between a photonic and circulating current state happens quickly around $\Phi_\alpha = 0.7~\Phi_0$, as shown in Fig.~\ref{fig:fq_spec_and_taud}a, providing more than 10~GHz of frequency space where the flux qubit mode will interact with TLS. The critical feature for evaluating TLS is the fast flux sweep that transits a large frequency space. More details on the state preparation and readout of these devices are in Ref.~\cite{readout_paper}. We use flux qubits to satisfy the design requirements, however, this approach works with any qubit variety that can undergo fast flux sweeps, for example, an appropriately designed tunable transmon could sweep between 15~GHz and 5~GHz to replicate this technique.

We measure the ensemble of TLS in the sensitive portion of the flux qubit spectrum by preparing the qubit in the $|1\rangle$ (photonic) state at $\Phi_\alpha = 0$ (Appendix~\ref{app:prep}), and observing the time dependence of the survival probability on the flux qubit ramp, where the ramp is from $\Phi_\alpha = 0$ to $\Phi_\alpha = \Phi_0$. The speed of the ramp sets the energy velocity during the flux qubit and TLS interaction. We refer to the ramp of $\Phi_\alpha$ as annealing the flux qubit.

The flux qubit and TLS interact such that there is an avoided crossing between their states during the flux qubit anneal process. The probability that the excitation remains in the flux qubit after passing through an avoided crossing is approximated by the Landau-Zener equation. A product over Landau-Zener expressions gives the probability that the flux qubit remains in the excited state after passing through every TLS in the frequency range swept in the anneal. That is,

\begin{equation} \label{eq:plz}
P_{LZ} = \prod_{i=1}^{N}\exp(-\pi^2 S_i^2 / v_i),
\end{equation}

\noindent where $P_{LZ}$ is the survival probability from the set of Landau-Zener transitions, $S_i$ is the splitting strength of the $i$`th TLS, and $v_i = (\frac{df}{dt})_i$ is the energy velocity through the $i$`th TLS. As the energy velocity depends inversely on the anneal time, the survival probability will form a decaying exponential, as shown in Fig.~\ref{fig:fq_spec_and_taud}b. We call the characteristic time of this decaying exponential $\tau_D$.

\section{\label{sec:model}Flux Qubit Loss Validation}

\begin{figure}[t]
\includegraphics[width=0.5\textwidth]{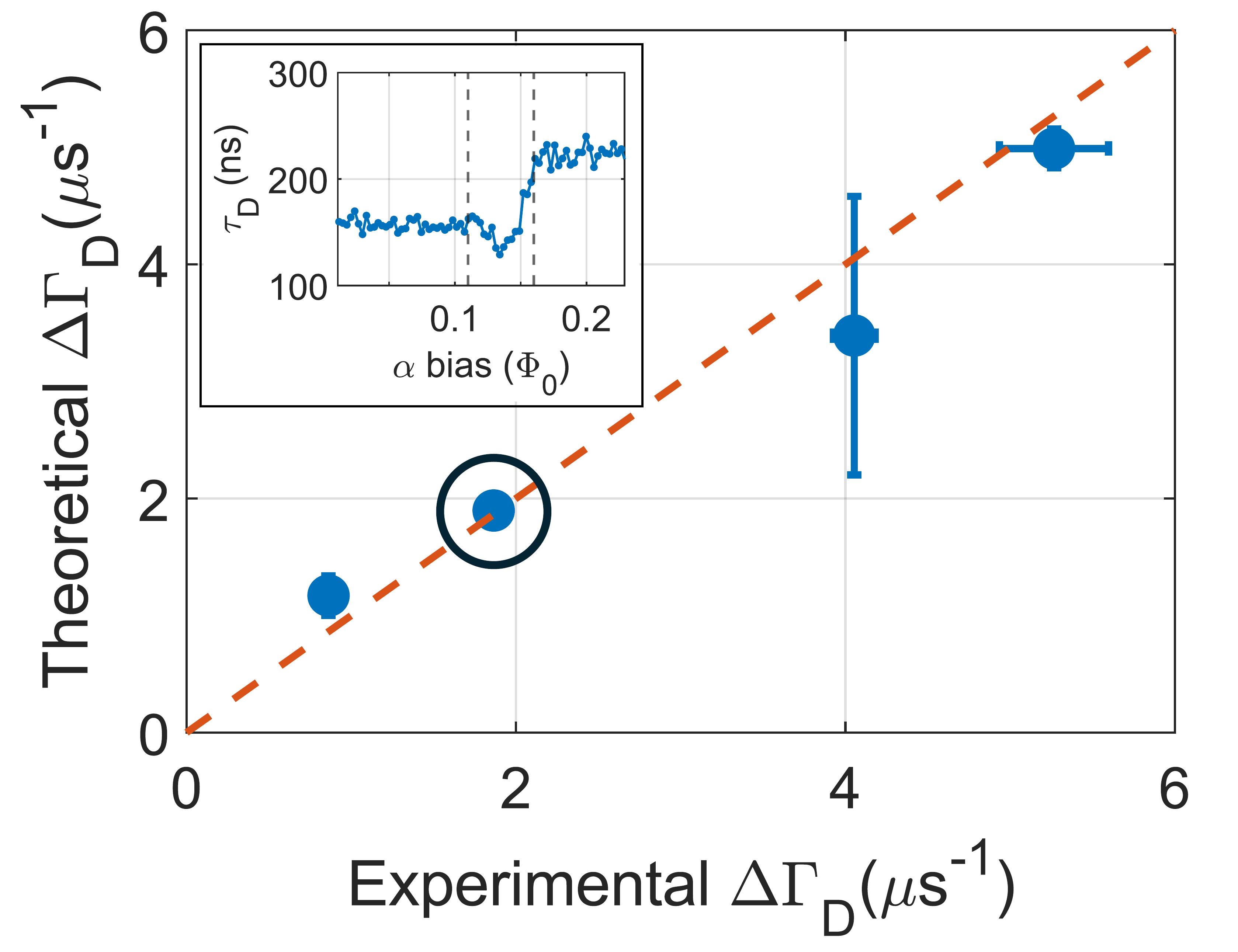}
\caption{\label{fig:model_validation} Comparison of measured change in $\Gamma_D$ versus predicted change due to a TLS. TLS cause a step-change in $\tau_D$ as a function of the starting qubit frequency, an example is shown in the inset. The vertical dashed lines set the boundaries for where the TLS is strongly interacting at the starting flux for the scan, causing an instability in the $\tau_D$ measurement. We average data in the left region (starting qubit frequency above the TLS frequency) and compare it to the data averaged in the right region (starting qubit frequency below the TLS frequency) to measure the change in $\Gamma_D$ (Experimental $\Delta\Gamma_D$). We use Eq.~\ref{eq:gammad} to predict the expected change (Theoretical $\Delta\Gamma_D$). Horizontal error bars are calculated from the standard error in the average $\tau_D$ measurements on either side of the TLS step. Vertical error bars are calculated by propagating the error in the experimentally-determined model inputs to Eq.~\ref{eq:gammad}. The diagonal dashed line represents perfect correlation.}
\end{figure}

The loss from $N$ TLS can be expressed as rates that sum to give

\begin{equation} \label{eq:gammad}
1/\tau_D = \Gamma_D = \sum_{i=1}^{N} \frac{\pi^2 S_i^2}{\Delta\Phi(\frac{df}{d\Phi})_i},
\end{equation}

\noindent where the energy velocity is replaced with the numerical calculation as a function of flux, and $\Delta\Phi$ is the flux window over which the qubit interacts with the TLS \cite{Dai_2025}. To demonstrate the model of the interaction, we measure the impact that individual TLS have on $\tau_D$ in experiments where $\tau_D$ is measured as a function of static $\alpha$ bias. The $\Phi_\alpha$ bias detunes the flux qubit, changing the qubit frequency at the start of the anneal. When the flux qubit anneal starts above the TLS frequency, the TLS will contribute its term in $\Gamma_D$. However, when the qubit anneal starts below the TLS, then it no longer contributes, and there is a clear step-change in $\Gamma_D$ \cite{Tan_2015}. We can compare the change in $\Gamma_D$, $\Delta\Gamma_D$, to a direct characterization of the inputs to Equation \ref{eq:gammad}. $S_i$ is determined by the frequency of vacuum Rabi oscillations, and $(\frac{df}{d\Phi})_i$ is extracted from the measured flux qubit frequency spectrum. These inputs give a prediction for $\Delta\Gamma_D$ that can be directly compared with the observed measured $\Gamma_D$ step. The comparison is shown in Fig.~\ref{fig:model_validation}, and supports our model for the effect of strongly coupled TLS on $\tau_D$.

With the effects of individual TLS modeled, we move towards modeling the distribution of $\tau_D$ in our devices to estimate the defect density. This requires modeling the distribution of the inputs to Eq.~\ref{eq:gammad}: $S_i$ and $(\frac{df}{d\Phi})_i$. The distribution of $(\frac{df}{d\Phi})_i$ is estimated by calculating the flux qubit spectrum from design parameters and assuming TLS have independent and uniformly distributed frequencies. To estimate the distribution of TLS coupling strengths $S_i$, we assume that all TLS have equal magnitude dipole moments, use finite element modeling (FEM) to determine the electric fields at all interfaces, and use a Monte Carlo method to distribute TLS throughout the FEM-determined electric fields.

For our FEM simulations, we assume a dielectric thickness of 5~nm in the metal-air (MA) interfaces on the capacitor pad and surrounding traces and a dielectric thickness of 1.5~nm in the Josephson junctions. Integrating the electric field energy in the metal oxide volumes results in a participation ratio of 86\% in the junctions. This implies that strongly coupled TLS in the junctions are responsible for the majority of photon loss during the anneal. As the junction area is comparatively small, the number of TLS interactions in any given anneal is likewise a relatively small number, and this small number will lead to a large device-to-device variation in $\tau_D$.

\begin{figure}[tbp]
\includegraphics[width=0.5\textwidth]{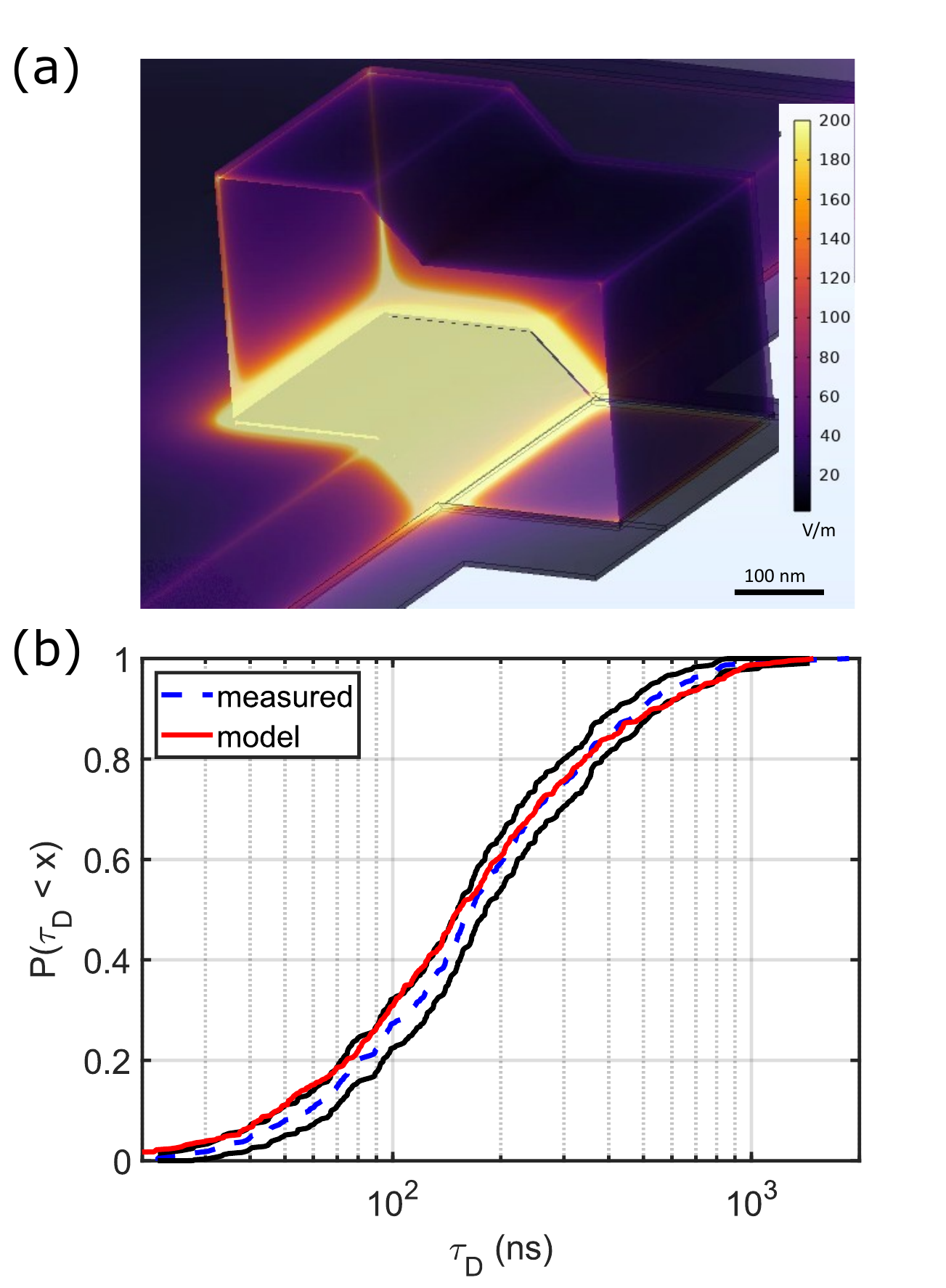}
\caption{\label{fig:cdf_compare} (a) COMSOL simulation results for electric field distribution in and around a flux qubit junction. (b) Empirical cumulative distribution function of $\tau_D$ results (blue, dashed) with 67\% confidence intervals (black, solid) compared with Monte Carlo TLS model results (red, solid). }
\end{figure}

Our Monte Carlo method places TLS at random locations in and around the junction, weighted by the dielectric volume, with random dipole orientations ($\eta$) and tunneling barrier heights ($\theta$) sampled from the STM-predicted distribution. The electric field at that location, dipole orientation, barrier height, and TLS dipole moment are sufficient to calculate the TLS-qubit splitting size $S = 2|E|d \cos{\eta}\sin{\theta}$. Fitting the model to our data, discussed in detail in Section \ref{sec:metrics_from_fab_splits}, we find that a dipole moment of 2.5~Debye provides the best fit (see Fig.~ \ref{fig:cdf_compare}b). The number of TLS generated by the model is left as a free parameter when fitting test data to provide an estimate of the material defect density.

\section{Metrics from Fabrication Splits}
\label{sec:metrics_from_fab_splits}

Both the validation experiment and modeling provide support that $\tau_D$ is dominated by TLS in and near the junctions, and can be readily compared between devices to determine device performance so long as the underlying spectra are comparable. However, junction critical current variations leading to spectrum differences are expected as the junction is the target for process improvements. To account for the changes in the spectrum, we define a scaled $\tau_D$, $\zeta$. The number of TLS that the flux qubit will interact with scales with the sensitive frequency range, and therefore the qubit frequency at $\Phi_\alpha=0$, $f_0$. The TLS splitting strengths scale with both frequency and flux qubit capacitance, $S \propto \sqrt{f_0 C}$, and the energy velocity scales linearly with frequency, $v \propto f_0$. From Eq.~\ref{eq:gammad}, the design and fabrication independent metric is $\zeta = 2\pi \tau_D f_{0}\frac{C}{C_0}$, where $C_0$ is a reference shunt capacitance; we choose $C_0 = 50$~fF.

The data in this paper comes from 1496 flux qubits, fabricated on chips with 60 qubits each, distributed across 16 wafers. These wafers are categorized by process splits beginning with the baseline process (BLP) split. Fig.~\ref{fig:cdf_compare} shows the result of fitting the model to the BLP test data. The baseline process features Dolan bridge junctions lithographically defined with a deep ultraviolet (DUV) technique, and the data set includes data from 4 of these wafers. Other splits are categorized by the deviation between their processing and the BLP split. Splits on junction oxidation time were carried out, resulting in junctions with different critical current densities ($J_c$), and are denoted as Jc XXX in $\rm A/cm^2$. The thick bottom electrode (TBE) split, inspired by Ref. \cite{Wolff_2026}, increases the thickness of the bottom electrode to 100~nm up from 60~nm. The EBL splits have Dolan bridge junctions defined with EBL. The EBL-BOE split refers to the addition of a buffered oxide etch step prior to junction deposition. Finally, EBL-Man is the only split where the junctions have a different geometry. Instead of Dolan bridge style junctions, these parts have Manhattan-style junctions with the junction area reduced by $\sim$5x.

\begin{figure}[tbp]
\includegraphics[width=0.5\textwidth]{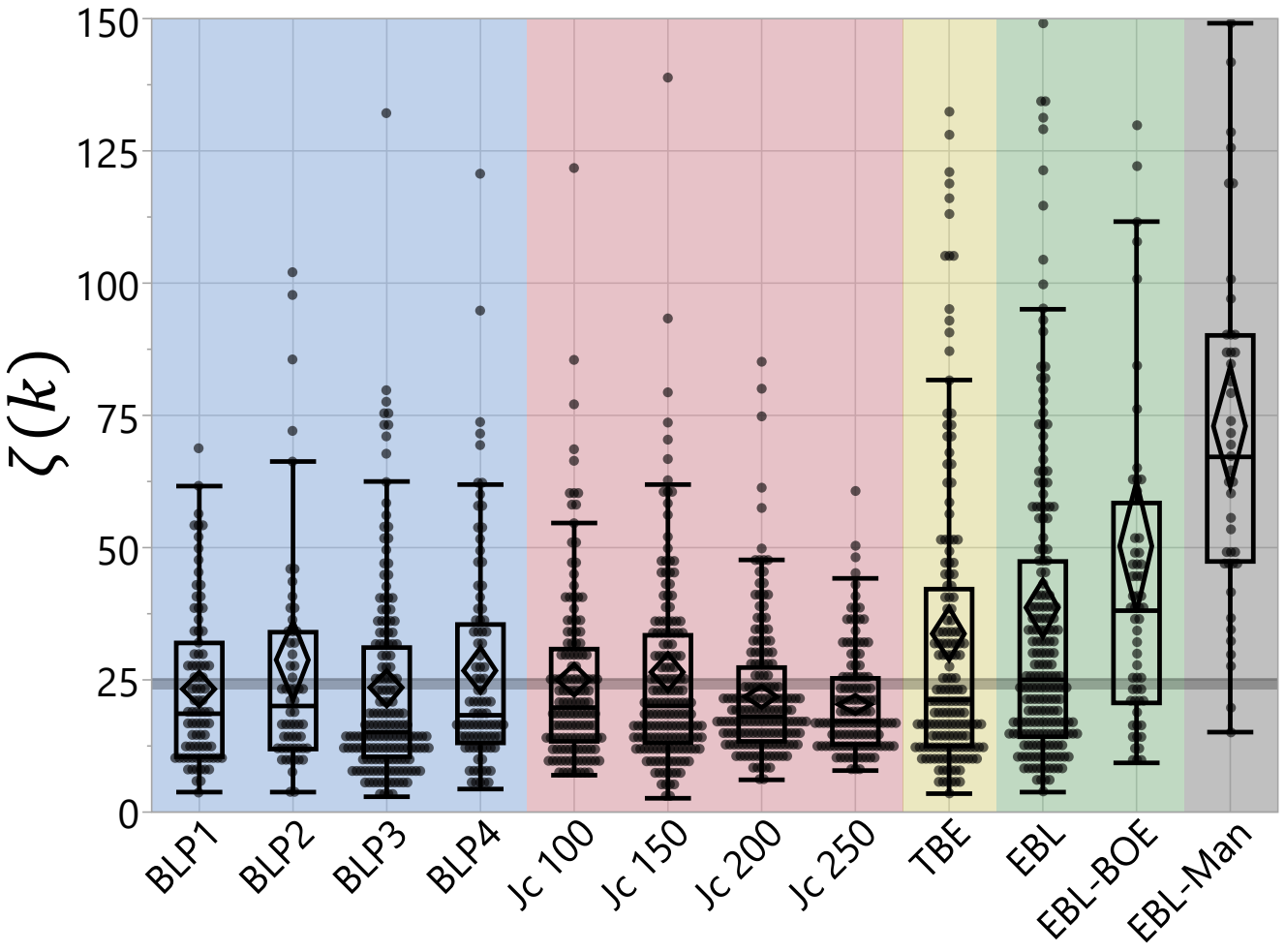}
\caption{\label{fig:zeta} Measurements of $\zeta = 2\pi\tau_Df_0\frac{C}{C_0}$ as a function of experimental split. Each data point is a measurement on a different flux qubit, with a total of 1496 flux qubits represented in this dataset. Vertical shaded bars group families of splits: (blue) baseline processing, (red) $J_c$ splits, (yellow) thicker bottom electrode, (green) EBL, and (grey) EBL with small-area Manhattan-style junctions. The horizontal grey band is the single standard error interval of mean $\zeta$ in the BLP split data.}
\end{figure}

Fig.~\ref{fig:zeta} shows the measured $\zeta$ across fabrication variations. We compare each split to the set of  BLP wafers (blue). First, the $J_c$ split data (red) shows a lack of change in $\zeta$ across a 2.5x variation in $J_c$. Next, we observe a $33\%$ improvement from increasing the thickness of the bottom electrode (yellow) from the BLP thickness of 60~nm to 100~nm. Changing the lithography technique to EBL from the BLP deep UV (DUV) process resulted in an $85\%$ improvement (green, left), with some evidence that the addition of a buffered oxide etch (BOE) wafer pre-clean (green, right) further improves device performance. Finally, reducing the junction area by switching to small-area ($\rm 0.01~\upmu m^2$) Manhattan-style junctions (grey), while increasing $J_c$ to 700~$\rm A/cm^2$, from our standard-area ($\rm 0.05~\upmu m^2$) Dolan bridge junctions dramatically changes both the average $\zeta$ and the shape of the distribution. The distributions differ primarily in the population of low-flier $\zeta$ values, with the small-area junctions having a flatter distribution with fewer low fliers. Statistical tests of the data provide a clear ranked order in wafer performance: EBL-Man $>$ EBL-BOE $>$ EBL $>$ TBE $>$ Jc = BLP (Appendix~\ref{app:stats}).

\begin{figure}[tbp]
\includegraphics[width=0.5\textwidth]{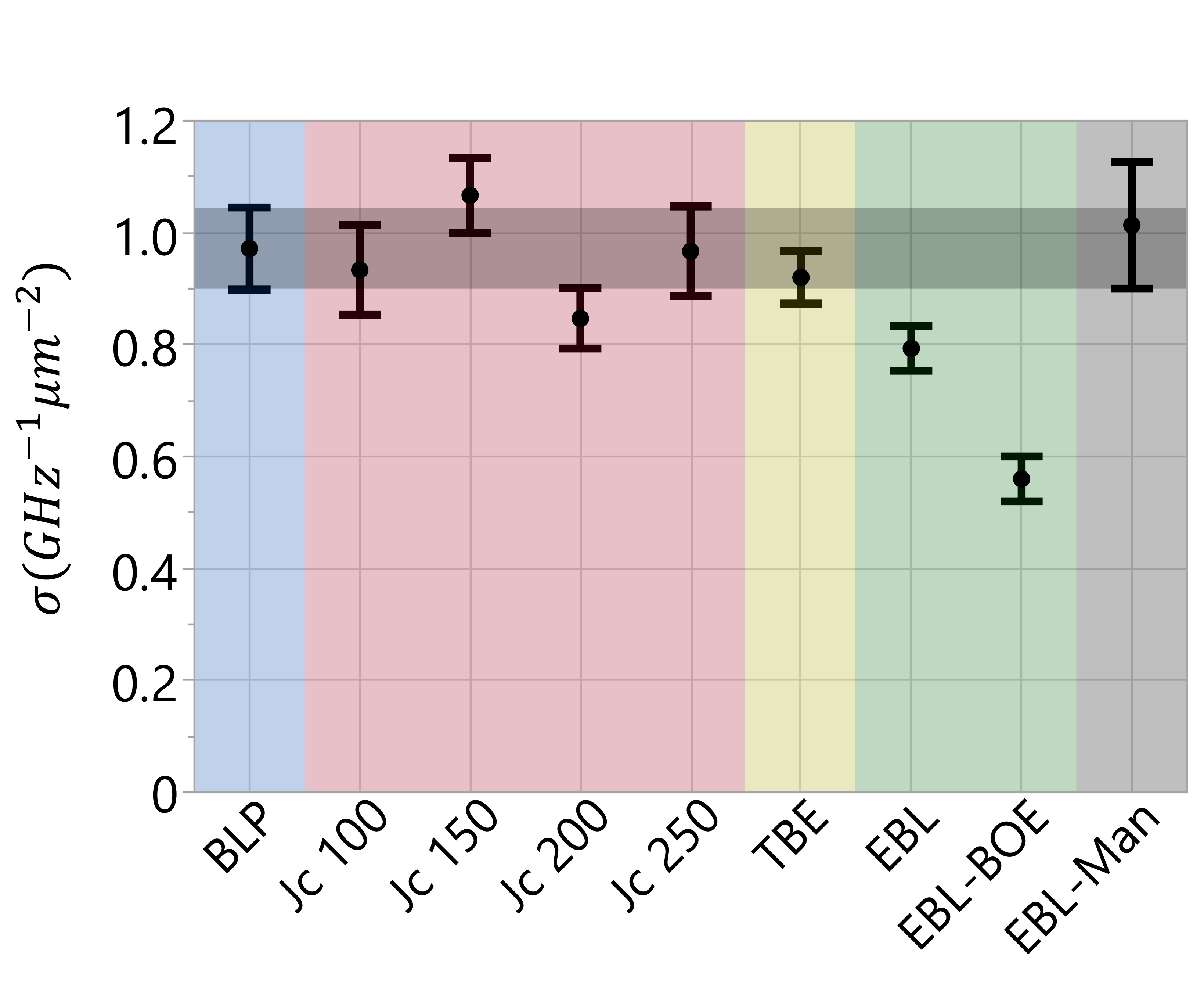}
\caption{\label{fig:sigma_metrics} Results from fitting distributions of measured $\tau_D$ values with a Monte Carlo model of TLS loss with the TLS density as the only free parameter. Each measured distribution is resampled 32 times and fit with the model. The data points are the mean TLS densities. Error bars are a single standard deviation in the fit results. Vertical shaded bars group families of splits: (blue) baseline processing, (red) $J_c$ splits, (yellow) thicker bottom electrode, (green) EBL, and (grey) EBL with small-area Manhattan-style junctions. The horizontal grey band is the 67\% confidence interval in the baseline processed (BLP) data set.}
\end{figure}

To help understand the variations in $\zeta$, we determine $\sigma$ for each wafer split. Defect densities are determined by fitting $\tau_D$ distributions with distributions generated from our Monte Carlo technique using $\sigma$ as the only free parameter, as in Fig.~\ref{fig:cdf_compare}b. The primary model inputs are the calculated flux qubit spectrum from Fig.~\ref{fig:fq_spec_and_taud}a and the simulated electric field distribution for either the Dolan (Fig.~\ref{fig:cdf_compare}a) or Manhattan junction geometries. Both model inputs are affected by $J_c$: higher $J_c$ changes the spectrum such that the anneal now involves interacting with a larger number of TLS, and the single-photon electric fields are stronger at higher frequencies. To account for these effects, the model inputs are scaled using the wafer median $f_0$ measurements. The results for $\sigma$ are presented in Fig.~\ref{fig:sigma_metrics}. We find that the defect density is relatively stable across the BLP, $J_c$, TBE, and EBL-Man splits with values close to $\rm \sigma = 1.0~GHz^{-1}\upmu m^{-2}$.

The relative stability of $\sigma$ across the $J_c$ splits indicates that defect density is independent of oxidation time in the tested parameter range. The $\sigma$ result for the EBL-Man split indicates that the $\zeta$ improvement on that split is fully accounted for by the change in junction geometry, reducing the number of defects in the junction without reducing the density. Two wafer splits resulted in improved defect density: EBL and EBL-BOE. First, this suggests that the EBL resist is less prone to defects when applied to our Dolan bridge geometry. It is unclear why this defect density improvement did not translate to the Manhattan geometry, nor is it clear why the model did not show an improvement in $\sigma$ for TBE, which had a statistically significant improvement over BLP in $\zeta$. Second, the $\sigma$ extraction also points to the BOE process improving the lossy interfaces in and around the junction. Since our modeling suggests that 86\% of the TLS contribution to $\tau_D$ comes from the junction barrier, this implies the BOE clean would need to be improving the junction barrier to see the observed $\sigma$ reduction. The BOE clean is performed on the wafer before the junction deposition, so the mechanism by which this is accomplished is unclear and deserves further investigation.

\section{\label{sec:conclusion} Conclusion}
We have demonstrated a high-throughput method for measuring the effect of fabrication processing on strongly coupled TLS. The method leverages the loss from Landau-Zener transitions during a flux qubit anneal across several GHz of frequency space. The dominant loss channels during this readout pulse are strongly coupled TLS in the Josephson junction oxide barriers, with defects near the junction also contributing. We support the validity of this method by (1) comparing observed photon loss during the anneal to that predicted by directly-measured TLS parameters, and (2) matching Monte Carlo simulations of loss to measured distributions of device performance across multiple orders of magnitude. We show that the contribution of strongly coupled TLS to photon loss can be distilled into a single metric, $\tau_D$, which can be scaled into $\zeta$ for comparison across devices with varying $J_c$ and shunt capacitance. Our technique enables rapid evaluation of interventions that aim to mitigate junction defects by quantifying their impact. Furthermore, we use this technique to identify BOE as a process that reduces the density of strongly coupled TLS.

\begin{acknowledgments}

This work was supported in part by the United States Government (USG).

\end{acknowledgments}

\appendix

\section{\label{app:author}Author List and Contributions}

\noindent The author list for the research presented here is given in alphabetical order below:
\\
\\
\noindent Trent Borman,
Jeffrey Botimer, 
Michael Chilcote,
Bradley G. Christensen,
Dylan Cowger,
Rod DiCiro,
Nick Edwards,
Michael Gottschalk,
Aurelius L. Graninger,
Justin Hackley,
Emma Huckestein,
Danny Jensen,
Shawn Keebaugh,
Kelin Kelcourse-Oquendo,
Tim Kohler,
Alex Krick,
Jerome Mlack,
Danny Paz,
Paige Quarterman,
Shawn Reed,
Derek Reitz,
Chris Rotella,
Andrew Schwarzkopf,
Nathan Siwak,
Ryan Stein,
Joel D. Strand,
James Sturm,
Ian Thompson,
Nilesh Tralshawala,
Pat Warner,
Jihee Yang,
Laura Yu,
Vicky Zheng,
Jason Ziskind
\\
\\
\noindent The contribution(s) of each author are listed below by author initials:
\\
\\
\noindent Manuscript preparation: MG, BGC, MC, AS
\\\noindent Experiment conceptualization: BGC, JB, MG, MC, RS, JDS
\\\noindent Experiment development: MG, MC, RS, JB
\\\noindent Data collection: JM, NE, DJ, JS, SR, JY, JZ, DC, EH
\\\noindent Data analysis: MG
\\\noindent Simulations: MG, TK
\\\noindent Device design: AS, IT, KKO, RD
\\\noindent Device fabrication: PW, CR, VZ, SK, JH, TB
\\\noindent Support: ALG, AK, DP, PQ, DR, NS, NT, LY
\\\noindent Project supervision: BGC

\section{\label{app:stats}Statistical Tests}
To characterize the statistical significance of the process changes, we use a Kruskal-Wallis test with pairwise Wilcoxon comparisons, as implemented in JMP Pro 17. The Kruskal-Wallis test estimates the probability, $P_{KW}$, that the null-hypothesis is true given the measurement outcomes. In this test, the null-hypothesis is that each data set in their respective by-factors are sampled from the same probability distribution. Here, the by-factors are wafers, and the sampled metric is $\zeta$. Looking only at the subset of data that includes the BLP wafers and $J_c$ splits, the test outputs $P_{KW} = 0.1$, failing to refute the null-hypothesis at a $0.05$ confidence level. This demonstrates the wafer metrics are consistent enough that there are not outlier wafers without changing the fabrication process beyond varying $J_c$. Applying the test to all the data in Fig.~\ref{fig:zeta}, however, results in $P_{KW} < 0.001$, strongly indicating that the wafers are not identical. 

We look at the pairwise Wilcoxon results to understand which splits are outperforming the baseline. This test outputs $P_W$, the probability that the pair of data sets are sampled from different probability distributions. Furthermore, the result is signed such that the test predicts which of the underlying probability distributions has a higher median. The EBL-Man wafer beats every other wafer head-to-head with $P_W < 0.0001$. The EBL-BOE wafer beats every wafer except for EBL-Man head-to-head with $P_W < 0.01$ with EBL as the closest comparison. EBL beats every BLP and $J_c$ split with $P_W<0.045$. EBL vs TBE is a null result with $P_W = 0.14$. Finally, TBE has mixed results. It beats two $J_c$ splits and one BLP wafer, with the remaining BLP and $J_c$ comparisons being null results. This results in the ranked order in the wafer performances described in the main text: EBL-Man $>$ EBL-BOE $>$ EBL $>$ TBE $>$ Jc = BLP. 

\section{\label{app:prep}State Preparation}
To prepare the qubit in the $|1\rangle$ photonic state, we use a rapid adiabatic passage (RAP) technique. First, we idle the flux qubit in the photonic state ($\Phi_\alpha=0$) to decay to the ground state. We then apply a small negative tilt ($\Delta$ bias) to ensure we form a consistent circulating current state, e.g., $|L\rangle$. We raise the barrier ($\Phi_\alpha = \Phi_0$) to form the circulating current ground state. We then quickly reverse the tilt bias, preserving the circulating current state (still $|L\rangle$), except the circulating current state is now the excited state. We then drop the barrier ($\Phi_\alpha \rightarrow 0$) in 10 ns to create the $|1\rangle$ photonic state. Note that we do sweep through the TLS we are planning on characterizing during state preparation, however, unlike the $\tau_D$ measurement, where the anneal durations are hundreds of ns to $\upmu$s, the preparation anneal is fast (10 ns), minimizing the population swap.

Further details of state preparation can be found in Ref.~\cite{readout_paper}.

\bibliographystyle{unsrt}
\bibliography{references}

\end{document}